\documentclass[11pt]{amsart}
\usepackage{geometry}
\usepackage{oldgerm}
\usepackage{amssymb} 
\usepackage{mathrsfs} 
\usepackage{amsmath}
\usepackage{latexsym}
\usepackage[all]{xy}
\usepackage{amsthm}
\usepackage{enumerate}
\usepackage{bm}
\usepackage{here}
\usepackage{arydshln}
\usepackage{graphicx}
\usepackage{color}
\usepackage{mathtools}
\usepackage{caption}

\usepackage[pagewise]{lineno}

\DeclarePairedDelimiter{\abs}{\lvert}{\rvert}

\allowdisplaybreaks

\theoremstyle{plain} 
\newtheorem{thm}{Theorem}[section] 
\newtheorem{lem}[thm]{Lemma} 
\theoremstyle{definition} 
\newtheorem{ex}[thm]{Example} 
\newtheorem{rem}[thm]{Remark} %

\newcommand{\ltr}{{}^\mathrm t\hspace{-0.5mm}}
\newcommand{\lr}{{}^\mathrm r\hspace{-0.5mm}}
\newcommand{\ld}{{}^\mathrm d\hspace{-0.5mm}}

\newcommand{\pmat}[1]{\begin{pmatrix} #1 \end{pmatrix}}

\newcommand{\BigFig}[1]{\parbox{12pt}{\huge #1}}
\newcommand{\BigZero}{\BigFig{0}}

\title[Minimum weights of codes over rings generated by Kronecker products]{Minimum weights of codes over integer residue rings generated by Kronecker products of\\certain integer matrices}

\author[N. Ojiro]{Norifumi Ojiro}
\address{
Graduate School of Software
Information Science, Iwate Prefectural University, 152-52, Sugo, Takizawa, Iwate, 020-0693, Japan}
\email{norifumi.ojiro@gmail.com}
\author[H. Matsui]{Hajime Matsui}
\address{Graduate School of Science and Engineering, Kagoshima University, 1-21-35 Korimoto, Kagoshima, 890-0065, Japan}
\email{matsui@sci.kagoshima-u.ac.jp}

\date{}


\begin{document}

\begin{abstract}
It is known that codes over integer residue rings are uniquely represented by certain integer matrices called reduced generator matrices. In this paper, we show that the Kronecker product of the reduced generator matrices of two codes represents a code whose length and alphabet cardinality are the products of those values of the original two codes. 
Moreover, we show that, if both the two codes are self-dual (resp. reversible), the Kronecker product code is also self-dual (resp. reversible), and if at least one of the two self-dual codes is of Type II, the Kronecker product code is also of Type II. 
As the main theorem, we give formulas to compute the minimum Hamming, Lee and Euclidean weights of the Kronecker product code from those of the original two codes. Using these results, one can make Type II codes whose length, alphabet cardinality and minimum Lee and Euclidean weights can be arbitrarily large at the same time.
\end{abstract}
\maketitle

\section{Introduction}\label{sec1}
For any positive integer $m$, we denote integer residue ring $\mathbb{Z}/m\mathbb{Z}$ by $\mathbb{Z}_m$. For some positive integer $l$, we call a submodule of $(\mathbb{Z}_m)^l$ a $\mathbb{Z}_m$-code of length $l$. $\mathbb{Z}_m$-codes have been widely studied as a natural generalization of linear codes over a finite field $\mathbb{F}_q$, e.g. \cite{BDHO},\cite{CS1},\cite{HM},\cite{M1},\cite{M2},\cite{OM}.
For construction of linear codes, tensor product is important because it can be utilized for constructing extremal self-dual codes \cite{N}.
The following fact is fundamental:
when the parameter of an $\mathbb{F}_q$-linear code $C_i$ is $[n_i,k_i,d_i]$ for $i=1,2$, that of the tensor product code $C_1\otimes_{\mathbb{F}_q}C_2$ is $[n_1n_2,k_1k_2,d_1d_2]$, see e.g. \cite[Chapter 18, \S2]{MS}.
It is worth generalizing this fact to the case of $\mathbb{Z}_m$-codes. 
However, just using tensor products over $\mathbb{Z}_m$ does not work, e.g., the minimum Hamming, Lee and Euclidean weights of the $\mathbb{Z}_4$-code $C$ generated by $(2,2)$ are 2, 4 and 8, respectively, while $C\otimes_{\mathbb{Z}_4}C=\{(0,0,0,0)\}$ and each weight is clearly 0.

In this paper, we show analogous theorems for $\mathbb{Z}_m$-codes with the above fact by applying reduced generator matrices \cite{M2}, which are certain square matrices with entries in $\mathbb{Z}$ and uniquely determined for each $\mathbb{Z}_m$-code.
We first see that the Kronecker product of the reduced generator matrices of a $\mathbb{Z}_{m_1}$-code $C_1$ of length $l_1$ and a $\mathbb{Z}_{m_2}$-code $C_2$ of length $l_2$ generates a $\mathbb{Z}_{m_1m_2}$-code $C_3$ of length $l_1l_2$. We also show that if both $C_1$ and $C_2$ are self-dual (resp. reversible), then $C_3$ is also self-dual (resp. reversible), and for self-dual $C_1,C_2$, if at least one of them is of Type II, $C_3$ is also of Type II, where a self-dual $\mathbb{Z}_{2k}$-code is called Type II if the Euclidean weights of all codewords are multiples of $4k$. As the main theorem, we give formulas to compute the minimum Hamming, Lee and Euclidean weights of $C_3$ from those of $C_1$ and $C_2$. By this theorem, when $C_1,C_2$ equal $C$ of the previous paragraph, it is easily derived that $C_3$ is a $\mathbb{Z}_{16}$-code of length 4 and its the minimum Hamming, Lee and Euclidean weights are 2, 16 and 64 respectively.

This paper is organized as follows. In Section 2 we define necessary symbols and prepares lemmas needed to prove the main theorem.
In Section 3 we investigate the Kronecker product of reduced generator matrices, in particular shows that it preserves self-duality and reversibility.
In Section 4 we give a statement of the main theorem and its proof. In Section 5 we show that the Kronecker product of the reduced generator matrices of a Type II code and a self-dual code generates a Type II code. In the last of the section, an example of a Type II $\mathbb{Z}_{16}$-code of length and minimum Euclidean weight 64 is given as an application of our results. In Section 6, we conclude this research by mentioning future work.

\section{Preliminaries}
From now on, we fix a complete set of representatives of $\mathbb{Z}_m$ to $\{0,1,\dots,m-1\}$.
We denote by $M_l(\mathbb{Z})$ the set of $l$-by-$l$ matrices with entries in $\mathbb{Z}$ and by $GL_l(\mathbb{Z})$ the set of invertible elements of $M_l(\mathbb{Z})$. For a $\mathbb{Z}_m$-code $C$ of length $l$, there exists $G\in M_l(\mathbb{Z})$ such that $\mathbb{Z}^lG\supset m\mathbb{Z}^l$ and $C=\mathbb{Z}^lG/m\mathbb{Z}^l$.
We call such $G$ a {\it generator matrix} of $C$. Then, $G\in M_l(\mathbb{Z})$ is a generator matrix of a $\mathbb{Z}_m$-code of length $l$ if and only if $G$ satisfies $m\mathbb{Z}^l\subset\mathbb{Z}^lG$ if and only if there exists $A\in M_l(\mathbb{Z})$ such that $AG=mI_l$, where $I_l\in M_l(\mathbb{Z})$ is the identity matrix. Every generator matrix of a $\mathbb{Z}_m$-code is transformed into another one by elementary row operations over $\mathbb{Z}$. Any $G=(g_{i,j})\in M_l(\mathbb{Z})$ with $\det G\not=0$ can be uniquely transformed by such operations to Hermite normal form, that is, $G$ with $g_{i,j}=0$ for $j<i$ and $0\le g_{i,j}<g_{j,j}$ for $i<j$.
For any $G\in M_l(\mathbb{Z})$ with $\det G\not=0$, we say that $G$ in the Hermite normal form is {\it reduced}.
Thus every $\mathbb{Z}_m$-code is characterized by a unique reduced generator matrix.
We denote by $\{G\}_m^{(l)}$ the set of reduced generator matrices of $\mathbb{Z}_m$-codes of length $l$, that is, the set of reduced matrices $G\in M_l(\mathbb{Z})$ such that $AG=mI_l$ for some $A\in M_l(\mathbb{Z})$.
For $G\in\{G\}_m^{(l)}$, we put $C_G=\mathbb{Z}^lG/m\mathbb{Z}^l$.

The Hamming weight $w_\mathrm{H}(\bm{c})$ of $\bm{c}\in(\mathbb{Z}_m)^l$ is defined by the number of nonzero components of $\bm{c}$. We define the Lee (resp. Euclidean) weight of $\bm{c}=(c_1,\dots,c_l)$ as
$$
w_\mathrm{L}(\bm{c}):=\sum_{i=1}^l\min(m-c_i,c_i)\ \ \left({\rm resp.}\ w_\mathrm{E}(\bm{c}):=\sum_{i=1}^l\min\left((m-c_i)^2,c_i^2\right)\right).
$$
For $G\in\{G\}_m^{(l)}$, we denote by $d_\mathrm{H}(C_G)$, $d_\mathrm{L}(C_G)$ and $d_\mathrm{E}(C_G)$ the minimum Hamming, Lee and Euclidean weights of $C_G$ which are the minimal values of the Hamming, Lee and Euclidean weights for nonzero codewords of $C_G$, respectively.

Let $\mathcal{S}^{(l)}\subset  M_l(\mathbb{Z})$ denote the set of diagonal matrices with entries in $\{\pm 1\}$. 

\begin{lem}\label{del}
For any $\bm{c}\in(\mathbb{Z}_m)^l$ and $M\in\mathcal{S}^{(l)}$, one has $w_\mathrm{L}(\bm{c}M)=w_\mathrm{L}(\bm{c})$ and $w_\mathrm{E}(\bm{c}M)=w_\mathrm{E}(\bm{c})$. Then we can choose $M$ so that all components of $\bm{c}M$ are not more than $m/2$.
\end{lem}
\begin{proof}
The first assertion is immediate from that $c_i$ and $m-c_i$ for $\bm{c}=(c_1,\dots,c_l)$ are only interchanged if $m_{i,i}=-1$ for $M=(m_{i,j})$.
Let $U$ be the set of subscripts $i$ such that $c_i\ge m/2$. Take $M=(m_{i,j})\in\mathcal{S}^{(l)}$ so that $m_{i,i}=-1$ for $i\in U$. Then $i$-th components of $\bm{c}M$ are $m-c_i\le m/2$, thus the lemma has been proven.
\end{proof}

\begin{lem}[{\cite[Lemma 4]{M3}}]\label{l4}
Let $G=(g_{i,j})\in\{G\}_{m}^{(l)}$ with $l\ge2$.
If $g_{i,i}=m$ for some $1\le i\le l-1$ then $g_{i,i+1}=\cdots=g_{i,l}=0$.
\end{lem}

\section{Kronecker products of reduced generator matrices}
For $l_i$-by-$l_i'$ matrices $G_i=(g_{s,t}^{(i)})$ with $i=1,2$, the Kronecker product of $G_1$ and $G_2$ is the $l_1l_2$-by-$l_1'l_2'$ matrix defined by
$$
G_1\otimes G_2:=
\pmat{
g_{1,1}^{(1)}G_2&\dots&g_{1,l_1'}^{(1)}G_2\\
&\ddots&\vdots\\
\BigZero&&g_{l_1,l_1'}^{(1)}G_2
},
$$
for example cf.\ \cite{MS}.
\begin{lem}
For $G_1\in\{G\}_{m_1}^{(l_1)}$ and $G_2\in\{G\}_{m_2}^{(l_2)}$, the Kronecker product $G_1\otimes G_2$ belongs to $\{G\}_{m_1m_2}^{(l_1l_2)}$.
\end{lem}
\begin{proof}
Put $G_1\otimes G_2=(g_{i,j})$, $G_1=(g_{s,t}^{(1)})$ and $G_2=(g_{u,v}^{(2)})$. By definition,
$$
g_{i,j}=g_{l_2(s-1)+u,l_2(t-1)+v}=g_{s,t}^{(1)}g_{u,v}^{(2)},
$$
where $i=l_2(s-1)+u$ and $j=l_2(t-1)+v$.
If $i>j$, we have $l_2(s-t)>v-u$. Since $-l_2<v-u$, one has $s-t\ge0$, so $s>t$, or $s=t$ and $u>v$, and then $g_{i,j}=0$. If $i<j$, by the same argument $s\le t$, so $s<t$, or $s=t$ and $u<v$, and then $g_{i,j}<g_{j,j}$.
To sum up, $g_{i,j}=0$ for $i>j$ and $0\le g_{i,j}<g_{j,j}$ for $i<j$, and so $G_1\otimes G_2$ is reduced. Take $A_1\in M_{l_1}(\mathbb{Z})$ and $A_2\in M_{l_2}(\mathbb{Z})$ with $A_1G_1=m_1I_{l_1}$ and $A_2G_2=m_2I_{l_2}$. Then
$$
(A_1\otimes A_2)(G_1\otimes G_2)=A_1G_1\otimes A_2G_2=m_1I_{l_1}\otimes m_2I_{l_2}=m_1m_2I_{l_1l_2}.
$$
Therefore $G_1\otimes G_2\in\{G\}_{m_1m_2}^{(l_1l_2)}$.
\end{proof}

\begin{ex}
$$
{\arraycolsep=0.8mm
\renewcommand{\arraystretch}{0.5}
A_1G_1:=\pmat{4&-2\\0&1}\pmat{1&2\\0&4}=4I_2,\ \ A_2G_2:=\pmat{3&0&-1\\0&3&-2\\0&0&1}\pmat{1&0&1\\0&1&2\\0&0&3}=3I_3.
}
$$
Then $G_1\in\{G\}_4^{(2)}$ and $G_2\in\{G\}_3^{(3)}$, furthermore
$$
{\arraycolsep=0.8mm
\renewcommand{\arraystretch}{0.5}
A_1\otimes A_2=\pmat{12&0&-4&-6&0&2\\0&12&-8&0&-6&4\\0&0&4&0&0&-2\\0&0&0&3&0&-1\\0&0&0&0&3&-2\\0&0&0&0&0&1},\ \ 
G_1\otimes G_2=\pmat{1&0&1&2&0&2\\0&1&2&0&2&4\\0&0&3&0&0&6\\0&0&0&4&0&4\\0&0&0&0&4&8\\0&0&0&0&0&12},
}
$$
$(A_1\otimes A_2)(G_1\otimes G_2)=12I_6$. Thus $G_1\otimes G_2\in\{G\}_{12}^{(6)}$.
\end{ex}

\begin{rem}
\mbox{}
\begin{itemize}
\item
In the above example, $C_{G_1}$ consists of 4 codewords: $(0,0)G_1=(0,0)$, $(1,0)G_1=(1,2)$, $(2,0)G_1=(2,0)$ and $(3,0)G_1=(3,2)$. Similarly, $C_{G_2}$ consists of 9 codewords: $(0,0,0)$,$(1,0,1)$,$(0,1,2)$,$(1,1,0)$,$(2,0,2)$,$(0,2,1)$,$(2,1,1)$,$(1,2,2)$,$(2,2,0)$.
Generally for $G\in\{G\}_m^{(l)}$, the number $\abs{C_G}$ of $C_G$ can be calculated by $m^l/\det(G)$.
\item
Let $\bm{g}$ be a row vector of $G\in\{G\}_m^{(l)}$ satisfying the assumption of Lemma \ref{l4}. Although $\bm{g}$ is the zero codeword of $C_G$, for a nonzero codeword $\bm{c}\rq{}$ of $C_{G'}$ for $G\rq{}\in\{G\}_{m\rq{}}^{(l\rq{})}$ with $m\rq{}>1$, $\bm{g}\otimes\bm{c}\rq{}$ is to be a nonzero codeword of $C_{G\otimes G'}$.
\end{itemize}
\end{rem}

\begin{rem}
Let $m_1,m_2$ be positive integers with $\gcd(m_1,m_2)=1$, and
$$
\varGamma^{(l)}:\{G\}_{m_1}^{(l)}\times\{G\}_{m_2}^{(l)}\ni(G_1,G_2)\longmapsto G\in\{G\}_{m_1m_2}^{(l)}
$$
by $\mathbb{Z}^l G:=\mathbb{Z}^l G_1\cap \mathbb{Z}^l G_2$. Then for $G_1\in\{G\}_{m_1}^{(l_1)}$ and $G_2\in\{G\}_{m_2}^{(l_2)}$,
$$
\varGamma^{(l_1l_2)}(G_1\otimes I_{l_2},I_{l_1}\otimes G_2)=G_1\otimes G_2.
$$
Indeed, from definition there exist unique $B_1,B_2\in M_{l_1l_2}(\mathbb{Z})$ such that
$$
\varGamma^{(l_1l_2)}(G_1\otimes I_{l_2},I_{l_1}\otimes G_2)=B_1(G_1\otimes I_{l_2})=B_2(I_{l_1}\otimes G_2).
$$
Since $G_1\otimes I_{l_2}$ and $I_{l_1}\otimes G_2$ are commutative, it is concluded that $B_1=I_{l_1}\otimes G_2$ and $B_2=G_1\otimes I_{l_2}$. Therefore $\varGamma^{(l_1l_2)}(G_1\otimes I_{l_2},I_{l_1}\otimes G_2)=(I_{l_1}\otimes G_2)(G_1\otimes I_{l_2})=G_1\otimes G_2$.
\end{rem}

A code $C_G\subset(\mathbb{Z}_m)^l$ is {\it self-orthogonal} if $C_G$ is contained in its dual code, where the dual code is defined by 
$$
\left\{\bm{c}\in(\mathbb{Z}_m)^l\ \middle\vert\ \bm{c}\,\ltr\bm{c}\rq{}=0\ \ {\rm for\ all}\ \bm{c}\rq{}\in C_G\right\}.
$$
$C_G$ is {\it self-dual} if it equals the dual code.
We can easily show that $C_G$ is self-dual if and only if $G\,\ltr G\equiv O\pmod{m}$ and $\abs{C_G}=m^{l/2}$, equivalently $\det(G)=m^{l/2}$. 

The reversed code of $C_G$ is the code consisting of reversing of all codewords of $C_G$ with respect to coordinate order. Put $\lr G:=GJ_l$, where $J_l\in M_l(\mathbb{Z})$ is the backward identity matrix. Then $\lr G$ is clearly a generator matrix of the reversed code of $C_G$, but it is not reduced. A code which equals its reversed code is called a {\it reversible code}. It immediately follows that $C_G$ is reversible if and only if $\lr G=MG$ for some $M\in GL_l(\mathbb{Z})$.

\begin{lem}\label{l1}
Let $G\in\{G\}_m^{(l)}$. Then, $C_G$ is reversible if and only if $GJ_lA\equiv O\pmod{m}$.
\end{lem}
\begin{proof}
If $C_G$ is reversible then there exists $M\in GL_l(\mathbb{Z})$ such that $MG=\lr G$. Therefore $GJ_lA=(\lr G)A=MGA=mM\equiv O\pmod{m}$. Conversely, put $M:=m^{-1}\,\lr GA$. Then $MG=\lr G$. Since $mM=GJ_lA\equiv O\pmod{m}$, the matrix $M$ belongs to $M_l(\mathbb{Z})$. Further $\det(M)=\pm1$ by $AG=mI_l$. Therefore $M\in GL_l(\mathbb{Z})$, and so $C_G$ is reversible. 
\end{proof}

\begin{thm}\label{t2}
Let $G_1\in\{G\}_{m_1}^{(l_1)}$ and $G_2\in\{G\}_{m_2}^{(l_2)}$. If both $C_{G_1}$ and $C_{G_2}$ are reversible (resp. self-dual) then $C_{G_1\otimes G_2}$ is reversible (resp. self-dual).
\end{thm}
\begin{proof}
Let $A_1G_1=m_1I_{l_1}$ and $A_2G_2=m_2I_{l_2}$. If both $C_{G_1}$ and $C_{G_2}$ are reversible, by Lemma \ref{l1}
\begin{align*}
(G_1\otimes G_2)(J_{l_1}\otimes J_{l_2})(A_1\otimes A_2)=G_1J_{l_1}A_1\otimes G_2J_{l_2}A_2\equiv O_{l_1l_2}\pmod{m_1m_2},
\end{align*}
and so $C_{G_1\otimes G_2}$ is reversible. For the self-duality,
\begin{align*}
(G_1\otimes G_2)\,\ltr(G_1\otimes G_2)&=(G_1\otimes G_2)\,(\ltr G_1\otimes \ltr G_2)\\
&=G_1\,\ltr G_1\otimes G_2\,\ltr G_2\\
&\equiv O_{l_1l_2}\pmod{m_1m_2}.
\end{align*}
Further, since
$$
\abs{C_{G_1\otimes G_2}}=(m_1m_2)^{l_1l_2}/\det(G_1\otimes G_2)=(m_1m_2)^{l_1l_2}/\det(G_1)^{l_2}\det(G_2)^{l_1},
$$
$\det(G_1)=m_1^{l_1/2}$ and $\det(G_2)=m_2^{l_2/2}$, we have $\abs{C_{G_1\otimes G_2}}=
(m_1m_2)^{l_1l_2/2}$, and so $C_{G_1\otimes G_2}$ is self-dual. This completes the proof.
\end{proof}

\begin{rem}
Let $G_1\in\{G\}_{m_1}^{(l_1)}$ and $G_2\in\{G\}_{m_2}^{(l_2)}$. Given an isomorphism $\mathbb{Z}^{l_1l_2}\simeq\mathbb{Z}^{l_1}\otimes_{\mathbb{Z}}\mathbb{Z}^{l_2}$, there exists an isomorphism as $\mathbb{Z}/m_1m_2\mathbb{Z}$-modules: 
$$
(\mathbb{Z}^{l_1l_2}G_1\otimes G_2)/m_1m_2\mathbb{Z}^{l_1l_2}\simeq(\mathbb{Z}^{l_1} G_1\otimes_\mathbb{Z}\mathbb{Z}^{l_2}G_2)/(m_1\mathbb{Z}^{l_1}\otimes_\mathbb{Z} m_2\mathbb{Z}^{l_2}).
$$
This indicates how a code generated by the Kronecker product of reduced generator matrices is represented by tensor products of $\mathbb{Z}$-modules.  
\end{rem}

\renewcommand{\thefootnote}{\fnsymbol{footnote}}
\section{Main results}
\subsection{Hamming weights}
\begin{thm}\label{ht}
Let $G_1\in\{G\}_{m_1}^{(l_1)}$ and $G_2\in\{G\}_{m_2}^{(l_2)}$. Then\footnote{If $G_1=m_1I_{l_1}$ then $C_{G_1}=\{\bm{0}\}$ as a $\mathbb{Z}_{m_1}$-code, but $C_{G_1\otimes G_2}\neq\{\bm{0}\}$ as a $\mathbb{Z}_{m_1m_2}$-code if $G_2\neq m_2I_{l_2}$.}
$$
d_\mathrm{H}(C_{G_1\otimes G_2})=
\begin{cases}
d_\mathrm{H}(C_{G_2})&if\ G_1=m_1I_{l_1},\ G_2\neq m_2I_{l_2},\\
d_\mathrm{H}(C_{G_1})&if\ G_1\neq m_1I_{l_1},\ G_2=m_2I_{l_2},
\end{cases}
$$
and moreover, for $G_1\neq m_1I_{l_1}$, $G_2\neq m_2I_{l_2}$,
$$
d_\mathrm{H}(C_{G_1\otimes G_2})=\min(d_\mathrm{H}(C_{G_1}),d_\mathrm{H}(C_{G_2})).
$$
\end{thm}
\begin{proof}
Assume that $G_1=m_1I_{l_1},\ G_2\neq m_2I_{l_2}$. Then $C_{G_1\otimes G_2}=\left(C_{m_1G_2}\right)^{l_1}$, so $d_\mathrm{H}(C_{G_1\otimes G_2})=d_\mathrm{H}(C_{m_1G_2})$. Since $C_{m_1G_2}$ is a $\mathbb{Z}_{m_1m_2}$-code consisting of codewords $(m_1c_1,\dots,m_1c_{l_2})$ for $(c_1,\dots,c_{l_2})\in C_{G_2}$, one observes that $m_1c_i=0\in\mathbb{Z}_{m_1m_2}$ if and only if $c_i=0\in\mathbb{Z}_{m_2}$. This implies the first assertion.
 
Assume that $G_1\neq m_1I$, $G_2\neq m_2I$. Put $G_k=(g_{i,j}^{(k)})$ for $k=1,2$.

{\bf(The case where $g_{i,i}^{(k)}<m_k$ for all $i$ and at least one $k$.)}\\
Without loss of generality, we may assume $k=1$. Since the $l_1$-th row vector of $G_1$ is of the form $\bm{g}_{l_1}^{(1)}=\left(0,\dots,0,g_{l_1,l_1}^{(1)}\right)$ with $g_{l_1,l_1}^{(1)}<m_1$, one has $d_\mathrm{H}(C_{G_1})=1$. Therefore $w_\mathrm{H}\left(\bm{g}_{l_1}^{(1)}\otimes\bm{g}_{l_2}^{(2)}\right)=1$ for the $l_2$-th row vector $\bm{g}_{l_2}^{(2)}$ of $G_2$, and so $d_\mathrm{H}(C_{G_1\otimes G_2})=1=\min(d_\mathrm{H}(C_{G_1}),d_\mathrm{H}(C_{G_2}))$.

{\bf(The case where $g_{i,i}^{(1)}=m_1$ and $g_{k,k}^{(2)}=m_2$ for some $i,k$.)}\\
Let $\bm{c}^{(1)}\in C_{G_1}$ such that $w_\mathrm{H}(\bm{c}^{(1)})=d_\mathrm{H}(C_{G_1})$.
By Lemma \ref{l4}, the components of $\bm{g}_k^{(2)}$ are zero except $g_{k,k}^{(2)}$, and so $d_\mathrm{H}(C_{G_1})=w_\mathrm{H}(\bm{c}^{(1)}\otimes\bm{g}_k^{(2)})\ge d_\mathrm{H}(C_{G_1\otimes G_2})$. Similarly $d_\mathrm{H}(C_{G_2})\ge d_\mathrm{H}(C_{G_1\otimes G_2})$. Thus $\min(d_\mathrm{H}(C_{G_1}),d_\mathrm{H}(C_{G_2}))\ge d_\mathrm{H}(C_{G_1\otimes G_2})$. \\
To prove the opposite inequality, we represent $\bm{c}\in C_{G_1\otimes G_2}$ as 
\begin{align*}
\bm{c}&=\sum_{s=1}^{l_1}\bm{c}_s\left(g_{s,1}^{(1)}G_2,\dots,g_{s,l_1}^{(1)}G_2\right)\ {\rm for}\ \bm{c}_s=(c_{s,1},\dots,c_{s,l_2})\in(\mathbb{Z}_{m_1m_2})^{l_2}\\
&=\bm{c}_1\left(g_{1,1}^{(1)}G_2,\dots,g_{1,l_1}^{(1)}G_2\right)+\bm{c}_2\left(O,g_{2,2}^{(1)}G_2,\dots,g_{2,l_1}^{(1)}G_2\right)+\cdots.
\end{align*}
First, assume that $G_1\not\equiv O\pmod{m_2}$.
Then if $\bm{c}$ is nonzero, there exists $j$ with $1\le j\le l_1$ such that $\sum_{s=1}^jg_{s,j}^{(1)}\bm{c}_s\not\equiv\bm{0}\pmod{m_2}$, and so $\left(\sum_{s=1}^jg_{s,j}^{(1)}\bm{c}_s\bmod{m_2}\right)G_2$ is a nonzero codeword of $C_{G_2}$.
Therefore
\begin{align*}
w_\mathrm{H}(\bm{c})&\ge w_\mathrm{H}\left(\sum_{s=1}^jg_{s,j}^{(1)}\bm{c}_sG_2\right)\ge w_\mathrm{H}\left(\left(\sum_{s=1}^jg_{s,j}^{(1)}\bm{c}_s\bmod{m_2}\right)G_2\right)
\ge d_\mathrm{H}(C_{G_2}).
\end{align*}
For the case where $G_1\equiv O\pmod{m_2}$, if $G_2\equiv O\pmod{m_1}$ then $m_1=m_2$, so $G_1=m_1I$ and $G_2=m_2I$, this contradicts our assumption. Thus $G_2\not\equiv O\pmod{m_1}$. Note that $d_\mathrm{H}(C_{G_1\otimes G_2})=d_\mathrm{H}(C_{G_2\otimes G_1})$ because $G_1\otimes G_2$ can be transformed by suitable row and column permutations to $G_2\otimes G_1$ (cf.\ \cite[Ch.\ 2]{G}) and such operations do not change the minimum Hamming weight of the code. Then by the above argument, for every nonzero codeword $\bm{c}$ of $C_{G_2\otimes G_1}$ we have $w_\mathrm{H}(\bm{c})\ge d_\mathrm{H}(C_{G_1})$. Hence $d_\mathrm{H}(C_{G_1\otimes G_2})\ge\min(d_\mathrm{H}(C_{G_1}),d_\mathrm{H}(C_{G_2}))$, and
this completes the proof.
\end{proof}

\begin{ex}
$$
G_1:=\pmat{1&0&2\\0&1&2\\0&0&3}\in\{G\}_3^{(3)},\ \ G_2:=\pmat{2&0&2\\0&1&2\\0&0&4}\in\{G\}_4^{(3)}.
$$
By easy computations, $d_\mathrm{H}(C_{G_1})=2$ and $d_\mathrm{H}(C_{G_2})=1$. Then by Theorem \ref{ht}, $d_\mathrm{H}(C_{G_1\otimes G_2})=1$. In fact, we can find $(0,0,0,0,0,0,0,6,0)$ as a codeword of $C_{G_1\otimes G_2}$ with Hamming weight $1$. 
\end{ex}

\subsection{Lee weights}
\begin{thm}\label{t3}
Let $G_1=(g_{i,j}^{(1)})\in\{G\}_{m_1}^{(l_1)}$ and $G_2=(g_{i,j}^{(2)})\in\{G\}_{m_2}^{(l_2)}$. Then
$$
d_\mathrm{L}(C_{G_1\otimes G_2})=
\begin{cases}
m_1\,d_\mathrm{L}(C_{G_2})&if\ G_1=m_1I_{l_1},\ G_2\neq m_2I_{l_2},\\
m_2\,d_\mathrm{L}(C_{G_1})&if\ G_1\neq m_1I_{l_1},\ G_2=m_2I_{l_2}.
\end{cases}
$$
For $G_1\neq m_1I_{l_1}$, $G_2\neq m_2I_{l_2}$, let
\begin{align*}
d_1&:=\min(d_\mathrm{L}(C_{G_1}),m_1),\ \ d_2:=\min(d_\mathrm{L}(C_{G_2}),m_2),\\
d_3&:=\min(d_\mathrm{L}(C_{G_1})d_\mathrm{L}(C_{G_2}),m_1\,d_\mathrm{L}(C_{G_2}),m_2\,d_\mathrm{L}(C_{G_1})).
\end{align*}
Let $g^{(k)}=\min\left\{g_{i,j}^{(k)}\neq0\,\middle\vert\,G_k=(g_{i,j}^{(k)})\right\}$. If $g^{(1)}g^{(2)}\ge \cfrac{m_1m_2}{2l_1l_2}$ then $d_\mathrm{L}(C_{G_1\otimes G_2})$ is equal to
\[\renewcommand\arraystretch{1.5}\begin{array}{rll}
\mbox{$({\rm C}.1)$}&d_\mathrm{L}(C_{G_1})d_\mathrm{L}(C_{G_2})&\mbox{if $g_{i,i}^{(1)}<m_1,\ g_{i,i}^{(2)}<m_2\ {for\ all}\ i$,}\\
\mbox{$({\rm C}.2)$}&d_\mathrm{L}(C_{G_2})d_1&\mbox{if $g_{i,i}^{(1)}=m_1\ {for\ some}\ i,\ g_{j,j}^{(2)}<m_2\ {for\ all}\ j$,}\\
\mbox{$({\rm C}.3)$}&d_\mathrm{L}(C_{G_1})d_2&\mbox{if $g_{i,i}^{(1)}<m_1\ {for\ all}\ i,\ g_{j,j}^{(2)}=m_2\ {for\ some}\ j$,}\\
\mbox{$({\rm C}.4)$}&d_3&\mbox{if $g_{i,i}^{(1)}=m_1,\ g_{j,j}^{(2)}=m_2\ {for\ some}\ i,j$.}
\end{array}\]
\end{thm}
\begin{proof}
The first assertion can be proven by the same argument with the first part of the proof of Theorem \ref{ht}.

{\bf(Proof of C.1)}\\
Let $\bm{c}_1=(c_1^{(1)},\dots,c_{l_1}^{(1)})\in C_{G_1}$ and $\bm{c}_2=(c_1^{(2)},\dots,c_{l_2}^{(2)})\in C_{G_2}$ such that $w_\mathrm{L}(\bm{c}_1)=d_\mathrm{L}(C_{G_1})$ and $w_\mathrm{L}(\bm{c}_2)=d_\mathrm{L}(C_{G_2})$. By Lemma \ref{del}, for $k=1,2$ we can find $M_k=(m_{i,j}^{(k)})\in\mathcal{S}^{(l_k)}$ such that all components of $\bm{c}_kM_k$ are not more than $m_k/2$.
Then
\begin{align*}
&d_\mathrm{L}(C_{G_1})d_\mathrm{L}(C_{G_2})\\
&=w_\mathrm{L}(\bm{c}_1)w_\mathrm{L}(\bm{c}_2)\\
&=w_\mathrm{L}(\bm{c}_1M_1)w_\mathrm{L}(\bm{c}_2M_2)\\
&=\sum_{i,j}\left(c_i^{(1)}m_{i,i}^{(1)}\right)\left(c_j^{(2)}m_{j,j}^{(2)}\right)=\sum_{i,j}d_i^{(1)}d_j^{(2)}.
\end{align*}
Put $\bm{d}_1=\left(d_1^{(1)},\dots,d_{l_1}^{(1)}\right)\in C_{G_1M_1}$ and $\bm{d}_2=\left(d_1^{(2)},\dots,d_{l_2}^{(2)}\right)\in C_{G_2M_2}$.
Since $\bm{d}_1\otimes\bm{d}_2$ is an element  with $d_i^{(1)}d_j^{(2)}\le m_1m_2/4$ of $C_{G_1M_1\otimes G_2M_2}$, we have
$$
\sum_{i,j}d_i^{(1)}d_j^{(2)}=w_\mathrm{L}(\bm{d}_1\otimes\bm{d}_2)\ge d_\mathrm{L}(C_{G_1M_1\otimes G_2M_2}).
$$
Since $G_1M_1\otimes G_2M_2=(G_1\otimes G_2)(M_1\otimes M_2)$ and $M_1\otimes M_2\in\mathcal{S}^{(l_1l_2)}$,
by Lemma \ref{del}
$$
d_\mathrm{L}(C_{G_1M_1\otimes G_2M_2})=d_\mathrm{L}(C_{G_1\otimes G_2}).
$$
Thus $d_\mathrm{L}(C_{G_1})d_\mathrm{L}(C_{G_2})\ge d_\mathrm{L}(C_{G_1\otimes G_2})$.

Let $\bm{c}$ be a nonzero codeword of $C_{G_1\otimes G_2}$. Then the $j$-th components $c_j$ of $\bm{c}$ are written as
$$
c_j=\sum_{i=1}^{l_1l_2}b_{i}g_{i,j}=\sum_{s=1}^{l_1}\sum_{u=1}^{l_2}b_{l_2(s-1)+u}g_{l_2(s-1)+u,l_2(t-1)+v}=\sum_{s,u}b_{l_2(s-1)+u}g_{s,t}^{(1)}g_{u,v}^{(2)}.
$$
From the assumption we have $-l_1l_2g^{(1)}g^{(2)}\le-m_1m_2/2$, equivalently
$$
l_1l_2(m_1m_2-1)g^{(1)}g^{(2)}\le m_1m_2(l_1l_2g^{(1)}g^{(2)}-1/2).
$$
Further,
$$b_{l_2(s-1)+u}g_{s,t}^{(1)}g_{u,v}^{(2)}\le m_1m_2-1\le(m_1m_2-1)g^{(1)}g^{(2)}$$
since $b_{l_2(s-1)+u}g_{s,t}^{(1)}g_{u,v}^{(2)}\in\mathbb{Z}_{m_1m_2}$. 
Therefore $c_j\le m_1m_2(l_1l_2g^{(1)}g^{(2)}-1/2)$, that is,
\begin{center}
$c_j-m_1m_2l_1l_2g^{(1)}g^{(2)}\le-m_1m_2/2$ and $c_j-m_1m_2(l_1l_2g^{(1)}g^{(2)}-1)\le m_1m_2/2$. 
\end{center}
This imples $0\le {c_j}'\le m_1m_2/2$ for ${c_j}'\equiv c_j\pmod{ m_1m_2}$, and thus one may assume $0\le c_j\le m_1m_2/2$ for all $j$.
For $c_j\neq0$, take nonzero vectors $\bm{b}_k=(b_1^{(k)},\dots b_{l_k}^{(k)})\in(\mathbb{Z}_{m_k})^{l_k}$ for $k=1,2$ such that 
$$
\sum_{s,u}b_s^{(1)}b_u^{(2)}g_{s,t}^{(1)}g_{u,v}^{(2)}\le
c_j,
$$
$b_t^{(1)}\le m_1/g_{t,t}^{(1)}-1$ and $b_v^{(2)}\le m_2/g_{v,v}^{(2)}-1$ for all $t,v$.
Then $\bm{b}_kG_k$ are nonzero codewords of $C_{G_k}$, and furthermore
\begin{align*}
w_\mathrm{L}(\bm{c})&=\sum_{j=1}^{l_1l_2}\min(m_1m_2-c_j,c_j)
=\sum_{j=1}^{l_1l_2}c_j
\\
&\ge\sum_{t,v}\sum_{s,u}b_s^{(1)}b_u^{(2)}g_{s,t}^{(1)}g_{u,v}^{(2)}\\
&=\sum_t\sum_sb_s^{(1)}g_{s,t}^{(1)}\sum_v\sum_ub_u^{(2)}g_{u,v}^{(2)}\\
&\ge w_\mathrm{L}(\bm{b}_1G_1)w_\mathrm{L}(\bm{b}_2G_2)\ge d_\mathrm{L}(C_{G_1})d_\mathrm{L}(C_{G_2}).
\end{align*}

{\bf(Proof of C.2,C.3)}\\
Since C.2 and C.3 are symmetric, it suffices to prove C.2.
Let $\bm{c}_1\in C_{G_1}$ and $\bm{c}_2\in C_{G_2}$ be as above. From the assumption $g_{i,i}^{(1)}=m_1$, by Lemma \ref{l4}
the components of the $i$-th row vector $\bm{g}_i^{(1)}$ of $G_1$ are
$g_{i,j}^{(1)}=0$ for $j\neq i$. Then
$$
d_\mathrm{L}(C_{G_1\otimes G_2})\le w_\mathrm{L}(\bm{g}_i^{(1)}\otimes\bm{c}_2)=m_1d_\mathrm{L}(C_{G_2}).
$$
Since $\bm{c}_1\neq\bm{g}_i^{(1)}$, by the same argument with the first half of the proof of C.1, we have $d_\mathrm{L}(C_{G_1\otimes G_2})\le d_\mathrm{L}(C_{G_1})d_\mathrm{L}(C_{G_2})$. 
The opposite inequality immediately follows from the second half of the proof of C.1 and $d_\mathrm{L}(C_{G_1})d_\mathrm{L}(C_{G_2})\ge d_1d_\mathrm{L}(C_{G_2})$.

{\bf(Proof of C.4)}\\
For a codeword $\bm{c}\in C_{G_1\otimes G_2}$ with the minimum Lee weight, the following three cases are considered:
\begin{center}
(A) $\bm{c}=\bm{g}_i^{(1)}\otimes\bm{c}_2$, 
(B) $\bm{c}=\bm{c}_1\otimes\bm{g}_j^{(2)}$, 
(C) $\bm{c}$ is neither (A) nor (B).
\end{center}
From (A) and (B), immediately $d_\mathrm{L}(C_{G_1\otimes G_2})=m_1d_\mathrm{L}(C_{G_2})$ and $m_2d_\mathrm{L}(C_{G_1})$, respectively. From (C) we have $d_\mathrm{L}(C_{G_1\otimes G_2})=d_\mathrm{L}(C_{G_1})d_\mathrm{L}(C_{G_2})$ by the proof of C.1. Hence the proof has been completed.
\end{proof}

\begin{rem}\label{modr}
If we consider ${G_i}':=G_i\bmod{m_i}$ instead of $G_i\in\{G\}_{m_i}^{(l_i)}$ with $G_i\neq m_iI_{l_i}$ for $i=1,2$, and denote by $C_{{G_i}'}$ the $\mathbb{Z}_{m_i}$-code generated by ${G_i}'$,
then we can simplify C.1-C.4 of Theorem \ref{t3} 
as
\begin{align*}
&d_{\rm L}(C_{{G_1}'\otimes{G_2}'})=d_{\rm L}(C_{{G_1}'})d_{\rm L}(C_{{G_2}'})=d_{\rm L}(C_{G_1})d_{\rm L}(C_{G_2}).
\end{align*}
Further, it is easy to see that if $C_{{G_1}'}$ and $C_{{G_2}'}$ are both reversible (resp. self-orthogonal) then $C_{{G_1}'\otimes{G_2}'}$ is also reversible (resp. self-orthogonal). However, the self-duality is generally not preserved. For example, let 
$$
{\arraycolsep=0.7mm
\renewcommand{\arraystretch}{0.5}
G_1:=\pmat{1&0&1&0\\0&1&0&1\\0&0&2&0\\0&0&0&2}\in\{G\}_2^{(4)},\ \ G_2:=\pmat{2&0\\0&2}\in\{G\}_4^{(2)}.
}
$$
Then $C_{{G_1}'},C_{{G_2}'}$ are self-dual.
On the other hand, $C_{{G_1}'\otimes{G_2}'}$ is a $\mathbb{Z}_{8}$-code of length $8$ generated by 4 codewords consisting of the cyclic shifts of $(2,0,0,0,2,0,0,0)$, and so $|C_{{G_1}'\otimes{G_2}'}|=4^4\neq 8^4$. Thus $C_{{G_1}'\otimes{G_2}'}$ is not self-dual. 
\end{rem}

\begin{rem}
If $l\le2$, automatically $d_\mathrm{L}(C_G)\le m$. Indeed, since $w_\mathrm{L}(c_i)\le m/2$ for any codeword $\bm{c}=(c_1,\dots,c_l)$ of $C_G$, one has $w_\mathrm{L}(\bm{c})\le ml/2\le m$. Therefore, whenever $l_1,l_2\le 2$, by Theorem \ref{t3} $d_\mathrm{L}(C_{G_1\otimes G_2})=d_\mathrm{L}(C_{G_1})d_\mathrm{L}(C_{G_2})$. But for $l_1$ or $l_2\ge3$, this formula does not generally hold, as seen in the following example.
\end{rem}
\begin{ex}
$$
{\arraycolsep=0.8mm
\renewcommand{\arraystretch}{0.5}
G_1:=\pmat{2&2&2\\
0&4&0\\
0&0&4}\in\{G\}_4^{(3)},\ \ G_2:=I_2\in\{G\}_6^{(2)}.
}
$$
Clearly 
\begin{center}
$d_\mathrm{L}(C_{G_1})=6$, $d_\mathrm{L}(C_{G_2})=1$ and $d_\mathrm{L}(C_{G_1\otimes G_2})=4$. 
\end{center}
Thus $d_\mathrm{L}(C_{G_1})d_\mathrm{L}(C_{G_2})\neq d_\mathrm{L}(C_{G_1\otimes G_2})$. But 
\begin{center}
$\min(4,d_\mathrm{L}(C_{G_1}))d_\mathrm{L}(C_{G_2})=d_\mathrm{L}(C_{G_1\otimes G_2})$,
\end{center}
this belongs to the case C.2. 
\end{ex}

By Theorem \ref{t3}, $d_\mathrm{L}(C_{G_1\otimes G_2})$ equals one of
$$
{\rm(1)}\,d_\mathrm{L}(C_{G_1})d_\mathrm{L}(C_{G_2}),\ {\rm(2)} \,m_1d_\mathrm{L}(C_{G_2}),\ {\rm(3)}\,m_2d_\mathrm{L}(C_{G_1}).
$$
We denote by $S$ the number of $G_1\otimes G_2$ for all $G_1\in\{G\}_{m_1}^{(l_1)}$, $G_2\in\{G\}_{m_2}^{(l_2)}$ such that $G_1\neq m_1I_1$, $G_2\neq m_2I_2$, and by $L_i$ for $i=1,2,3$ the numbers of $G_1\otimes G_2$ such that $G_1\neq m_1I_1$, $G_2\neq m_2I_2$ and $d_\mathrm{L}(C_{G_1\otimes G_2})$ equals the case ($i$) with $i=1,2,3$. We give numerical examples for $S,L_1,L_2,L_3$ with $l_1=l_2=3$ in Table \ref{tap1}, where we can confirm that $S=L_1+L_2+L_3$. 
\begin{table}[h]
\caption{Numerical examples for $S,L_1,L_2,L_3$ with $l_1=l_2=3$.}\label{tap1}
\begin{center}
\begin{tabular}{c|ccccc}
$(m_1,m_2)$&$S$&$L_1$&$L_2$&$L_3$\\
\hline
(3,5)&1701&1701&0&0\\
(3,4)&3456&3429&0&27\\
(5,2)&945&882&0&63\\
(4,2)&1920&1778&14&128\\
(6,2)&6705&6244&14&447
\end{tabular}
\end{center}
\end{table}

\subsection{Euclidean weights}
\mbox{}\\
The same argument with the proof of Theorem \ref{t3} deduces the following theorem.
\begin{thm}\label{t4}
Let $G_1=(g_{i,j}^{(1)})\in\{G\}_{m_1}^{(l_1)}$ and $G_2=(g_{i,j}^{(2)})\in\{G\}_{m_2}^{(l_2)}$. Then
$$
d_\mathrm{E}(C_{G_1\otimes G_2})=
\begin{cases}
m_1^2\,d_\mathrm{E}(C_{G_2})&if\ G_1=m_1I,\ G_2\neq m_2I,\\
m_2^2\,d_\mathrm{E}(C_{G_1})&if\ G_1\neq m_1I,\ G_2=m_2I.
\end{cases}
$$
For $G_1\neq m_1I$, $G_2\neq m_2I$, Let
\begin{align*}
d_1&:=\min(d_\mathrm{E}(C_{G_1}),m_1^2),\ \ d_2:=\min(d_\mathrm{E}(C_{G_2}),m_2^2),\\
d_3&:=\min(d_\mathrm{E}(C_{G_1})d_\mathrm{E}(C_{G_2}),m_1^2\,d_\mathrm{E}(C_{G_2}),m_2^2\,d_\mathrm{E}(C_{G_1})).
\end{align*}
Let $g^{(k)}=\min\left\{g_{i,j}^{(k)}\neq0\,\middle\vert\,G_k=(g_{i,j}^{(k)})\right\}$. If $g^{(1)}g^{(2)}\ge \cfrac{m_1m_2}{2l_1l_2}$ then
$d_\mathrm{E}(C_{G_1\otimes G_2})$ is equal to
\[\renewcommand\arraystretch{1.5}\begin{array}{rll}
\mbox{$({\rm C}.5)$}&d_\mathrm{E}(C_{G_1})d_\mathrm{E}(C_{G_2})&\mbox{if $g_{i,i}^{(1)}<m_1,\ g_{i,i}^{(2)}<m_2\ {for\ all}\ i$,}\\
\mbox{$({\rm C}.6)$}&d_\mathrm{E}(C_{G_2})d_1&\mbox{if $g_{i,i}^{(1)}=m_1\ {for\ some}\ i,\ g_{j,j}^{(2)}<m_2\ {for\ all}\ j$,}\\
\mbox{$({\rm C}.7)$}&d_\mathrm{E}(C_{G_1})d_2&\mbox{if $g_{i,i}^{(1)}<m_1\ {for\ all}\ i,\ g_{j,j}^{(2)}=m_2\ {for\ some}\ j$,}\\
\mbox{$({\rm C}.8)$}&d_3&\mbox{if $g_{i,i}^{(1)}=m_1,\ g_{j,j}^{(2)}=m_2\ {for\ some}\ i,j$.}
\end{array}\]
\end{thm}

Similarly with Remark \ref{modr}, if we take ${G_i}':=G_i\bmod{m_i}$ for $i=1,2$, the above C.5-C.8 can be simplified as
$$
d_{\rm E}(C_{{G_1}'\otimes{G_2}'})=d_{\rm E}(C_{{G_1}'})d_{\rm E}(C_{{G_2}'})=d_{\rm E}(C_{G_1})d_{\rm E}(C_{G_2}).
$$

\begin{rem}
If $l\le4$, automatically $d_\mathrm{E}(C_G)\le m^2$. Indeed, since $w_\mathrm{E}(c_i)\le m^2/4$ for any codeword $\bm{c}=(c_1,\dots,c_l)$ of $C_G$, one has $w_\mathrm{E}(\bm{c})\le m^2l/4\le m^2$. Therefore, whenever $l_1,l_2\le 4$, by Theorem \ref{t4} $d_\mathrm{E}(C_{G_1\otimes G_2})=d_\mathrm{E}(C_{G_1})d_\mathrm{E}(C_{G_2})$. But for $l_1$ or $l_2\ge5$, this formula does not generally hold, as seen in the following example.
\end{rem}
\begin{ex}\label{ee}
$$
{\arraycolsep=0.7mm
\renewcommand{\arraystretch}{0.5}
G_1:=\pmat{2&2&2&2&2\\
0&4&0&0&0\\
0&0&4&0&0\\
0&0&0&4&0\\
0&0&0&0&4}\in\{G\}_4^{(5)},\ \ G_2:=I_2\in\{G\}_6^{(2)}
.}
$$
Clearly $d_\mathrm{E}(C_{G_1})=20$ and $d_\mathrm{E}(C_{G_2})=1$. By a computation, $d_\mathrm{E}(C_{G_1\otimes G_2})=16\neq d_\mathrm{E}(C_{G_1})d_\mathrm{E}(C_{G_2})$. But $\min(d_\mathrm{E}(C_{G_1}),4^2)d_\mathrm{E}(C_{G_2})=d_\mathrm{E}(C_{G_1\otimes G_2})$, this belongs to the case C.6.
\end{ex}

By Theorem \ref{t4}, $d_\mathrm{E}(C_{G_1\otimes G_2})$ equals one of
$$
{\rm(1)}\,d_\mathrm{E}(C_{G_1})d_\mathrm{E}(C_{G_2}),\ {\rm(2)} \,m_1^2d_\mathrm{E}(C_{G_2}),\ {\rm(3)}\,m_2^2d_\mathrm{E}(C_{G_1}).
$$
Let $S$ be as in Table \ref{tap1}. We denote by $E_i$ for $i=1,2,3$ the numbers of $G_1\otimes G_2$ for all $G_1\in\{G\}_{m_1}^{(l_1)}$, $G_2\in\{G\}_{m_2}^{(l_2)}$ such that $G_1\neq m_1I_1$, $G_2\neq m_2I_2$ and $d_\mathrm{E}(C_{G_1\otimes G_2})$ equals the case ($i$) with $i=1,2,3$. We give numerical examples for $S,E_1,E_2,E_3$ with $l_1=2$ and $l_2=5$ in Table \ref{tap2}, where we can confirm that $S=E_1+E_2+E_3$. 
\begin{table}[h]
\caption{Numerical examples for $S,E_1,E_2,E_3$ with $l_1=2$ and $l_2=5$.}\label{tap2}
\begin{center}
\begin{tabular}{c|ccccc}
$(m_1,m_2)$&$S$&$E_1$&$E_2$&$E_3$\\
\hline
(2,2)&1492&1488&0&4\\
(2,3)&10652&10652&0&0\\
(3,2)&1865&1860&0&5\\
(4,2)&5222&5208&0&14\\
(3,3)&13315&13315&0&0\\
(2,4)&223952&223948&0&4\\
\end{tabular}
\end{center}
\end{table}

In Table \ref{tap2}, although $E_2=0$ for all $(m_1m_2)$, there are the cases where $E_2,E_3\neq0$. Indeed, for example, let $G_1\in\{G\}_4^{(5)}$ be as in Example \ref{ee} and $G_2=I_5\in\{G\}_2^{(5)}$. Then $d_\mathrm{E}(C_{G_1})=20$, $d_\mathrm{E}(C_{G_2})=1$ and $d_\mathrm{E}(C_{G_1\otimes G_2})=16={m_1}^2d_\mathrm{E}(C_{G_2})$. Further, we take
$$
{\arraycolsep=0.7mm
\renewcommand{\arraystretch}{0.5}
G_1':=I_5\in\{G\}_4^{(5)},\ \ 
G_2':=\pmat{1&1&1&1&1\\0&2&0&0&0\\0&0&2&0&0\\0&0&0&2&0\\0&0&0&0&2}\in\{G\}_2^{(5)}.
}
$$
Then $d_\mathrm{E}(C_{G_1'})=1$, $d_\mathrm{E}(C_{G_2'})=5$ and $d_\mathrm{E}(C_{G_1'\otimes G_2'})=4={m_2}^2d_\mathrm{E}(C_{G_1'})$. Therefore $E_2,E_3\neq0$ for $(m_1,m_2)=(4,2)$ and $(l_1,l_2)=(5,5)$.

\section{An application to Type II codes}
We denote by $\ld\{G\}_{m}^{(l)}$ the set consisting of $G\in\{G\}_{m}^{(l)}$ such that $C_G$ is self-dual.
For $G\in\ld\{G\}_{2k}^{(l)}$, the code $C_G$ is called {\it Type II} if $w_\mathrm{E}(\bm{c})\equiv0\pmod{4k}$ for all $\bm{c}\in C_G$ (cf.\ \cite{BDHO}).

\begin{lem}\label{ltype2}
Let $G\in\ld\{G\}_{2k}^{(l)}$. Then, $C_G$ is of Type II if and only if $w_\mathrm{E}(\bm{g}_i)\equiv0\pmod{4k}$ for every row vector $\bm{g}_i$ of $G$.
\end{lem}
\begin{proof}
Let $\bm{g}_i=(g_{i,1},\dots,g_{i,l})$ and $\bm{c}=\sum_{i=1}^{l}c_i\bm{g}_i\in C_G$ for $c_i\in\mathbb{Z}_{2k}$. Since 
$$
\left(\sum_{i=1}^lc_ig_{i,j}\right)^2=\sum_{i}{c_i}^2{g_{i,j}}^2+2\sum_{i<i'}c_ic_{i'}g_{i,j}g_{i',j}
$$
and 
$$
\left(2k-\sum_{i=1}^lc_ig_{i,j}\right)^2=4k^2-4k\sum_{i}c_ig_{i,j}+\left(\sum_{i=1}^lc_ig_{i,j}\right)^2,
$$
we have 
\begin{align*}
w_\mathrm{E}(\bm{c})&=\sum_{j=1}^{l}\min\left(\left(\sum_{i=1}^lc_ig_{i,j}\right)^2,\left(2k-\sum_{i=1}^lc_ig_{i,j}\right)^2\right)\\
&\equiv\sum_{j=1}^l\left(\sum_{i}{c_i}^2{g_{i,j}}^2+2\sum_{i<i'}c_ic_{i'}g_{i,j}g_{i',j}\right)\pmod{4k}\\
&=\sum_{i}{c_i}^2\sum_{j=1}^l{g_{i,j}}^2+2\sum_{i<i'}c_ic_{i'}\sum_{j=1}^lg_{i,j}g_{i',j},
\end{align*}
where
$$
\sum_{j=1}^l{g_{i,j}}^2\equiv w_\mathrm{E}(\bm{g}_i)\pmod{4k}\ {\rm and}\ \sum_{j=1}^lg_{i,j}g_{i',j}=\bm{g}_i\,\ltr\bm{g_}{i'}.
$$
Since $C_G$ is self-dual, $\bm{g}_i\,\ltr\bm{g}_{i'}\equiv0\pmod{2k}$, and so $w_\mathrm{E}(\bm{g}_i)\equiv0\pmod{4k}$ if and only if $w_\mathrm{E}(\bm{c})\equiv0\pmod{4k}$. 
\end{proof}

\begin{thm}\label{lt2}
For $G_1\in\ld\{G\}_{m_1}^{(l_1)}$ and $G_2\in\ld\{G\}_{m_2}^{(l_2)}$, if at least one of $C_{G_1}$ and $C_{G_2}$ is of Type II, $C_{G_1\otimes G_2}$ is also of Type II. 
\end{thm}
\begin{proof}
By Theorem \ref{t2}, $C_{G_1\otimes G_2}$ is self-dual. Let $G_1=(g_{i,j}^{(1)})$, $G_2=(g_{i,j}^{(2)})$ and $G_1\otimes G_2=(g_{i,j})$. Then $g_{i,j}=g_{l_2(s-1)+u,l_2(t-1)+v}=g_{s,t}^{(1)}g_{u,v}^{(2)}$. Say $C_{G_1}$ is of Type II. Then $m_1=2k$ for some positive integer $k$, and for $\bm{g}_s^{(1)}=(g_{s,1}^{(1)},\dots,g_{s,l_1}^{(1)})$,
$$
\sum_{t}{g_{s,t}^{(1)}}^2\equiv w_\mathrm{E}(\bm{g}_s^{(1)})
\equiv0\pmod{4k}.
$$
Therefore for $\bm{g}_i=(g_{i,1},\dots,g_{i,l_1l_2})$, since $C_{G_2}$ is self-dual,
\begin{align*}
w_\mathrm{E}(\bm{g}_i)&\equiv\sum_{j=1}^{l_1l_2}{g_{i,j}}^2\pmod{4km_2}\\&=\sum_{t,v}{g_{s,t}^{(1)}}^2{g_{u,v}^{(2)}}^2\\
&=\sum_{t}{g_{s,t}^{(1)}}^2\sum_{v}{g_{u,v}^{(2)}}^2\equiv0\pmod{4km_2}.
\end{align*}
By Lemma \ref{ltype2}, $C_{G_1\otimes G_2}$ is of Type II. 
\end{proof}

\begin{thm}[{\cite[Corollary 3.5]{BDHO}}]
Let $G\in\ld\{G\}_{2k}^{(l)}$ and $C_G$ a Type II code. If $\lfloor l/24\rfloor\le k-2$ then
$$
d_\mathrm{E}(C_G)\le4k(1+\lfloor l/24\rfloor).
$$
\end{thm}
For $G\in\ld\{G\}_{2k}^{(l)}$ with $\lfloor l/24\rfloor\le k-2$, a Type II code $C_G$ with $d_\mathrm{E}(C_G)=4k(1+\lfloor l/24\rfloor)$ is said to be {\it extremal}.

\begin{ex}\label{Ext}
Put
$$
{\arraycolsep=0.8mm
\renewcommand{\arraystretch}{0.5}
G_1:=\pmat{
1&0&0&0&1&1&1&0 \\ 
0&1&0&0&1&1&0&1 \\ 
0&0&1&0&1&0&1&1 \\
0&0&0&1&0&1&1&1 \\
0&0&0&0&2&0&0&0 \\ 
0&0&0&0&0&2&0&0 \\ 
0&0&0&0&0&0&2&0 \\ 
0&0&0&0&0&0&0&2 }\in\{G\}_{2}^{(8)},\ \ \ \ 
G_2:=\pmat{1&1\\0&2}\in\{G\}_{2}^{(2)}.
}
$$
Then $C_{G_1}$ is the extended Hamming code, i.e., the Type II $\mathbb{Z}_2$-code of length $8$ with $d_E(C_{G_1})=4$. The code $C_{G_2}$ is the repetition code of length $2$, i.e., the self-dual $\mathbb{Z}_2$-code of length $2$ with $d_E(C_{G_2})=2$. By C.8 of Theorem \ref{t4} and Theorem \ref{lt2}, $C_{G_1\otimes G_2}$ is a Type II $\mathbb{Z}_{4}$-code of length $16$ with $d_\mathrm{E}(C_{G_1\otimes G_2})=8=4\cdot2\cdot(1+\lfloor16/24\rfloor)$, so the code is extremal.
\end{ex}

\begin{ex}\label{E8}
$$
{\arraycolsep=0.8mm
\renewcommand{\arraystretch}{0.5}
G:=\pmat{
1&0&0&0&2&1&1&1 \\ 
0&1&0&0&3&2&1&3 \\ 
0&0&1&0&3&3&2&1 \\
0&0&0&1&3&1&3&2 \\
0&0&0&0&4&0&0&0 \\ 
0&0&0&0&0&4&0&0 \\ 
0&0&0&0&0&0&4&0 \\ 
0&0&0&0&0&0&0&4 }\in\{G\}_{4}^{(8)}.
}
$$
The code $C_G$ is an extremal Type II $\mathbb{Z}_4$-code of length $8$ with $d_\mathrm{E}(C_G)=8$ (cf.\ \cite{CS1}). 
By C.8 of Theorem \ref{t4} and Theorem \ref{lt2}, $C_{G\otimes G}$ is a Type II $\mathbb{Z}_{16}$-code of length $64$ with $d_\mathrm{E}(C_{G\otimes G})=8^2=64$. However, since $64<4\cdot8\cdot(1+\lfloor64/24\rfloor)=96$,
this code is not extremal, also see \cite{HM} for the existence of extremal Type II $\mathbb{Z}_{16}$-codes of length $64$. 
In addition, by \cite[Theorem 3.1]{BDHO} the lattice $\mathbb{Z}^{64}(G\otimes G)/\sqrt{16}$ is a $64$-dimensional even unimodular lattice with minimum norm $4<2(1+\lfloor64/24\rfloor)=6$, so this lattice is not extremal, also see \cite[Chapter 7]{CS} for connections between codes and lattices.
\end{ex}

\section{Conclusion}
Our results provide a way to easily get Type II codes with lengths, minimum Lee and Euclidean weights as large as one likes. Indeed, for $G$ of Example \ref{E8} and every positive integer $n\ge2$, we can consider $G^{\otimes n}=G\otimes\cdots\otimes G$ for $n$-copies of $G$. Then $C_{G^{\otimes n}}$ is a Type II $\mathbb{Z}_{4^n}$-code of length $8^n$ with $d_\mathrm{E}(C_{G^{\otimes n}})=8^n$.
Although our results have produced an extremal Type II $\mathbb{Z}_4$-code, in order to obtain more such codes, the results seem to need to combine with other construction, for example, Turyn's construction (cf.\ \cite{N}).

\vspace{5mm}
{\bf Addendum}

The condition $g^{(1)}g^{(2)}\ge\cfrac{m_1m_2}{2l_1l_2}$ in Theorems 4.3,4.7 is sufficient for which the formulas C.1-C.8 are valid. Unless the condition is satisfied, these formulas do not hold in general; a counterexample has been given in \cite[Appendix A]{W}. We note that all numerical examples calculated by the formulas in the published version
originally satisfy the condition.

\end{document}